\documentclass[aps,prl,preprint,superscriptaddress,showpacs]{revtex4-2}

\usepackage{graphicx}
\usepackage[english]{babel}
\usepackage{amsmath,amssymb,amsfonts,latexsym,amsbsy}
\usepackage{gensymb}
\usepackage{mathtools}
\usepackage[colorlinks=true,linkcolor=blue,citecolor=blue,urlcolor=blue]{hyperref}
\usepackage[dvipsnames, svgnames, x11names]{xcolor}
\usepackage{lineno}
\usepackage{siunitx}
\usepackage{url}
\usepackage{tikz}
\usepackage{upgreek}
\usepackage{bm}

\definecolor{lime}{HTML}{A6CE39}
\DeclareRobustCommand{\orcidicon}{
	\begin{tikzpicture}
	\draw[lime, fill=lime] (0,0) 
	circle [radius=0.16] 
	node[white] {{\fontfamily{qag}\selectfont \tiny ID}};
	\draw[white, fill=white] (-0.0625,0.095) 
	circle [radius=0.007];
	\end{tikzpicture}
	\hspace{-2mm}
}

\foreach \x in {A, ..., Z}{\expandafter\xdef\csname orcid\x\endcsname{\noexpand\href{https://orcid.org/\csname orcidauthor\x\endcsname}
			{\noexpand\orcidicon}}
}

\begin{document}


\title{Distributed coupling of two-level systems to phonons governs glassy low-temperature behavior}


\author{M. Molina-Ruiz\orcidA{}}
\email[Corresponding author: ]{manelmolinaruiz@gmail.com}
\affiliation{Department of Physics, University of California, Berkeley, California 94720, USA}

\author{T. J. Dauer}
\affiliation{Department of Physics, University of California, Berkeley, California 94720, USA}

\author{H. C. Jacks}
\altaffiliation[Present address: ]{Department of Physics, California Polytechnic University, San Luis Obispo, California 93407, USA}
\affiliation{Department of Physics, University of California, Berkeley, California 94720, USA}

\author{M. R. Abernathy\orcidD{}}
\altaffiliation[Present address: ]{The Johns Hopkins University Applied Physics Laboratory, Laurel, Maryland 20723, USA}
\affiliation{Naval Research Laboratory, Code 7130, Washington, DC 20375, USA}

\author{T. H. Metcalf\orcidE{}}
\affiliation{Naval Research Laboratory, Code 7130, Washington, DC 20375, USA}

\author{X. Liu\orcidF{}}
\affiliation{Naval Research Laboratory, Code 7130, Washington, DC 20375, USA}

\author{J. Jiang\orcidH{}}
\affiliation{Department of Physics, Northeastern University, Boston, Massachusetts 02115, USA}

\author{H.-P. Cheng\orcidI{}}
\affiliation{Department of Physics, Northeastern University, Boston, Massachusetts 02115, USA}

\author{F. Hellman\orcidG{}}
\affiliation{Department of Physics, University of California, Berkeley, California 94720, USA}


\date{\today}

\begin{abstract}
Amorphous solids exhibit universal anomalous properties at low temperatures that are commonly attributed to tunneling two-level systems (TLSs), yet the microscopic origin of these excitations and their coupling to phonons remain unresolved. In the standard tunneling model, the TLS--phonon coupling constant is usually treated as a single material-dependent parameter. Here, we combine low-temperature specific heat, mechanical loss, sound-velocity measurements, and atomistic simulations to test this assumption in amorphous silicon films whose atomic density, and thereby TLS density, can be systematically tuned by growth conditions. We find that the TLS density inferred from specific heat varies by more than three orders of magnitude with atomic density, whereas the acoustic response, quantified by the mechanical-loss plateau, saturates within the universal glassy range. This breakdown of proportionality between thermal and acoustic observables with increasing TLS density cannot be explained by a single coupling constant. Instead, our results show that TLS deformation potentials are broadly and non-uniformly distributed, so different experimental techniques probe different moments and regions of the TLS population and infer different effective TLS--phonon coupling constants. Atomistic simulations support a log-normal distribution of deformation potentials. We further extend previously observed correlations linking tunneling TLSs to excess vibrational states and thermally activated processes, suggesting a deeper connection among these different low-energy excitations in disordered solids. This distributed-coupling framework reconciles long-standing discrepancies between TLS densities extracted from thermal and acoustic measurements, suggests an explanation for the universal glassy range, and provides microscopic constraints for theories of amorphous materials.
\end{abstract}


\maketitle

\section{Introduction}
Amorphous solids are widely used in both fundamental research and technological applications at low temperatures (typically below 10~K). Despite decades of study, the microscopic origin of the universal low-temperature anomalies of disordered solids remains unresolved. Beyond their fundamental importance, the low-energy excitations associated with these anomalies are now recognized as a major source of dissipation and decoherence in superconducting quantum circuits and resonators~\cite{Martinis2005, Burnett2014, Muller2019}. This has renewed interest in the microscopic mechanisms governing the behavior of tunneling two-level systems (TLSs), particularly their coupling to phonons, which controls many thermal and acoustic properties of amorphous solids at low temperatures.

The standard tunneling model (STM) provides a framework in which these excitations arise from TLSs that interact with propagating phonons via the TLS--phonon coupling constant~\cite{Anderson1972, Phillips1972}. Within this picture, TLSs originate from the complex energy landscape of amorphous materials, where groups of atoms occupy two nearly degenerate configurations separated by an energy barrier. At low temperatures, transitions between these configurations occur predominantly via quantum tunneling~\cite{Jackle1972}, while at higher temperatures the same defects instead relax through thermally activated barrier crossing, as described in extensions of the model~\cite{Gilroy1981, Vacher1981}.

The STM provides a means to quantify the TLS density $\bar{P}$, which can be obtained, under certain assumptions, through measurements such as specific heat and mechanical loss. The specific heat $C_{\text{P}}(T)$ of amorphous dielectric solids at low temperatures can be expressed as $C_{\text{P}}(T) = c_1 T + c_3 T^3$, where $c_1$ is proportional to the TLS density, and $c_3 = c_{\text{D}} + c_{\text{ex}}$, where $c_{\text{D}}$ is the Debye specific-heat coefficient and $c_{\text{ex}}$ is an excess specific-heat coefficient believed to result from non-propagating harmonic modes~\cite{Stephens1973}, although shown to be unexpectedly proportional to $c_1$~\cite{Queen2013}. We note that alternative descriptions of $C_{\text{P}}$ that include a $T^5$ term, such as the soft-potential model, do not satisfactorily describe the specific-heat data of $a$-Si (see Ref.~\cite{Queen2013} and Supplemental Material~\cite{[{See Supplemental Material at }][{, which also includes Refs.~[12--14], for details on the derivation of Eq. 3, the statistical treatment of the deformation potentials, the parameters of fits reported in various figures, and the preparation conditions and properties of the $a$-Si films presented in this work.}]supplemental}\nocite{Doussineau1980, Golding1978, Ramos2004} for details). In more detail, $c_1$ is proportional to $n_0$, the density of TLSs that equilibrate with the phonon bath within the measurement timescale, given by
\begin{equation}
    n_0=\frac{6\,n_{\text{at}}}{\pi^2{k_\text{B}}^2N_\text{A}}c_1,
    \label{equation1}
\end{equation}
where $n_{\text{at}}$ is the atomic density, $k_\text{B}$ is the Boltzmann's constant, and $N_\text{A}$ is the Avogadro's number. The TLS density $\bar{P}$ is related to $n_0$ by the following relationship, first proposed by Black and Halperin~\cite{Black1977,Black1978}, and later experimentally verified~\cite{Meissner1981,Loponen1982}:
\begin{equation}
    n_0=\frac{1}{2} \ln{\left( \frac{4\,t}{\tau_\text{min}} \right)} \bar{P},
    \label{equation2}
\end{equation}
where $t$ is the experimental measurement time, and $\tau_\text{min}$ is the minimum TLS relaxation time, which can be approximated by 
\begin{equation}
    {\tau_{\text{min},\alpha}}^{-1} \approx \left( \frac{{\gamma_{\alpha}}^2}{{v_{\alpha}}^5} \right) \frac{2.3{k_B}^3 T^3}{\pi \rho \hbar^4},
    \label{equation3}    
\end{equation}
where the subscript $\alpha$ denotes the wave polarization, longitudinal ($\ell$) or transverse ($t$), $\gamma_\alpha$ is the TLS--phonon coupling constant, $v_\alpha$ is the sound velocity of the material, $\rho$ is the mass density, $\hbar$ is the reduced Planck's constant, and $T$ is the temperature at which $\gamma_\alpha$ and $v_\alpha$ are measured. The derivation of Eq.~\ref{equation3} from the expression of the relaxation time $\tau_i$ of a TLS in the dominant-phonon approximation is shown in the Supplemental Material~\cite{supplemental}.

The STM also establishes a relationship between mechanical loss ${Q^{-1}}(T)$ at low temperatures and $\bar{P}$. From approximately 0.1 to 10 K and in the kHz frequency range, ${Q^{-1}}(T)$ is dominated by relaxation mechanisms that result in a temperature-independent plateau ${Q_0}^{-1}$ given by
\begin{equation}
    {Q_{0,\alpha}}^{-1} = \frac{\pi}{2} \frac{\bar{P}{\gamma_\alpha}^2}{\rho {v_\alpha}^2},
    \label{equation4}
\end{equation}
Microscopically, the STM describes how each TLS $i$ interacts with phonons through its deformation potential $\gamma_{i,\text{mn}} \equiv \tfrac{1}{2}\,\partial\Delta_i/\partial{\varepsilon_{\text{mn}}}$, where $\varepsilon_{\text{mn}}$ is the local elastic strain tensor~\cite{Jackle1972}. The coupling constant $\gamma_{\alpha}$ is obtained by projecting the deformation potential onto the strain field of that mode, $\gamma_{i,\alpha} = \gamma_{i,\text{mn}}\, \varepsilon_{\alpha,\text{mn}}$, so that the experimentally inferred $\gamma_{\alpha}$ represents an effective average over the TLS population. Experimentally, $\gamma_{\alpha}$ has been determined for only a limited number of amorphous materials, either from combined analyses of acoustic attenuation and dissipation measurements~\cite{Doussineau1983, Berret1988}, from direct measurements of TLS relaxation times~\cite{Golding1976, Grabovskij2012, Meissner2021}, or from specific heat and acoustic properties~\cite{Duquesne1983, Molina-Ruiz2021a}.

An additional low-temperature property of disordered solids, observed from approximately 2 to 20 K, is the linear temperature dependence of the relative sound-velocity change $\Delta{v}/v_0$. Unlike the tunneling response described by the original STM, this behavior is commonly associated with thermally activated relaxation of the same TLSs and has been observed in a wide range of materials~\cite{WhiteJr1996}. It is empirically described by
\begin{equation}
    \frac{\Delta v_\alpha}{v_{0,\alpha}}=-\beta(T-T_0),
    \label{equation5}
\end{equation}
where $\Delta{v_\alpha}=v_\alpha-v_{0,\alpha}$, $v_{0,\alpha}$ is the sound velocity at a reference temperature $T_0$, and $\beta$ is a coefficient found to be broadly correlated with ${Q_0}^{-1}$, with an average relation $\beta \approx 0.5\,{Q_0}^{-1}$ but substantial material-to-material dispersion~\cite{WhiteJr1996}. The origin of this empirical correlation remains unclear. Hereafter, we omit the polarization subscript, as all vector quantities refer to transverse components unless otherwise specified.

The STM successfully explains many experimental observations, however, it remains fundamentally phenomenological, relying on assumptions about the microscopic nature of TLSs. In particular, it does not explain the long-known observation that ${Q_0}^{-1}$ of most amorphous materials lies within a narrow universal \textit{glassy range} from $10^{-4}$ to $10^{-3}$~\cite{Topp1996, Pohl2002}, nor does it resolve the contradictory values of $\bar{P}$ obtained from thermal and acoustic techniques~\cite{Hunklinger1975, Lasjaunias1975, Hunklinger1976, Stephens1976}. Moreover, the apparent universality of low-temperature glass properties has notable exceptions, particularly in the magnitude of the excess specific heat~\cite{Ramos2020}, and the values of ${Q_0}^{-1}$ below the glassy range~\cite{Liu1997a, Molina-Ruiz2021, Metcalf2021}. Other theoretical work has shown that TLS--TLS interactions can reduce the low-energy TLS density of states, modifying the predicted temperature dependence of several low-temperature properties~\cite{Churkin2021}. To account for the glassy range, interaction-based models have proposed that TLS--TLS interactions renormalize the TLS--phonon coupling and limit acoustic dissipation~\cite{Yu1988, Carruzzo2020}. Related work has proposed non-uniform distributions of TLS--phonon coupling strengths, based either on variations in the elastic dipole moments of TLS configurations~\cite{Carruzzo2020}, or on the statistical properties of the elastic coupling tensor~\cite{Burin2013}. Subsequent work extended the former approach to distributions of TLS couplings to strain and electric fields~\cite{Carruzzo2021}. These studies introduced the idea of distributed TLS couplings and their connection to TLS--TLS interactions and low-temperature acoustic and dielectric properties.

Although the STM assumes a broad distribution of TLS relaxation times, the TLS--phonon coupling constant has historically been treated as a single material-dependent parameter. Other approaches, including ``anomalous'' TLSs~\cite{Black1978} and the two-TLS model~\cite{Schechter2018}, introduced distinct types of TLSs with different coupling constants to address discrepancies between techniques used to determine $\bar{P}$. These models recognized that a single coupling constant may be insufficient and introduced discrete TLS populations with distinct coupling strengths. However, they leave open the need for a more general framework that can reconcile thermal and acoustic estimates of $\bar{P}$ while also accounting for the saturation of acoustic dissipation in amorphous systems. Together, these long-standing inconsistencies motivate a description of the TLS--phonon coupling beyond a single material-dependent parameter.

Most amorphous solids exhibit ${Q_0}^{-1}$ within the universal glassy range, with the best-known exceptions below this range being amorphous tetrahedrally bonded silicon- and germanium-based films~\cite{Liu1997a, Molina-Ruiz2021, Metcalf2021}. Amorphous silicon is particularly well suited to study TLS physics because its TLS density can be tuned over several orders of magnitude through growth conditions~\cite{Liu1998b, Liu2002, Liu2014}. Previous work linked this tunability to low-density regions associated with nanovoids~\cite{Jacks2022}. The correlation between low TLS density and growth conditions that lead to reduced enthalpy and configurational entropy indicates that the system is approaching a deeper position in the energy landscape, with fewer accessible structural excitations. This trend is consistent with the picture of amorphous solids provided by the random first-order transition theory~\cite{Xia2000, Lubchenko2007}, originally developed for the glass transition in supercooled liquids, in which decreasing configurational entropy is associated with increasingly stable, low-defect glassy states that approach the ideal-glass limit.

In our previous work, we showed that the atomic density of electron-beam-evaporated amorphous silicon ($a$-Si) films depends systematically on growth conditions, while elastic properties are governed primarily by the continuous amorphous network~\cite{Jacks2022}. Consistent with these structural trends, the coefficients $c_1$ and $c_{\text{ex}}$ extracted from low-temperature specific-heat measurements exhibit large variations that are well described solely by the atomic density of the films, whereas the Debye term $c_{\text{D}}$ and elastic properties depend only on growth temperature~\cite{Queen2013}. Positron spectroscopy further showed that density variations arise from nanovoids, supporting the conclusion that TLSs in $a$-Si are associated with low-density regions near nanovoids and vanish in high-density $a$-Si, while elastic properties are governed by the continuous $a$-Si network~\cite{Jacks2022}. High-resolution TEM, electron diffraction and Raman spectroscopy confirmed that all films remain amorphous over the full range of growth conditions~\cite{Queen2015, Jacks2022}.

Here, we show that the long-standing discrepancies between thermal and acoustic measurements of TLSs arise because TLS deformation potentials are broadly and non-uniformly distributed rather than characterized by a single coupling constant. Atomistic simulations support a log-normal form for this distribution, and the combined experimental and computational results show that different techniques probe different moments and regions of the TLS population. Once this distributed nature is taken into account, the apparent inconsistencies between different experimental techniques are naturally resolved. We further extend previously observed correlations between $n_0$ and $c_{\text{ex}}$, and between ${Q_0}^{-1}$ and $\beta$, pointing to connections between tunneling TLSs, excess vibrational states, and thermally activated processes.

\section{Experimental}
The $a$-Si films studied here were grown by electron beam evaporation from a 99.999\% pure silicon source, with growth temperatures ranging from 50 to 425 \degree C and growth rates ranging from 0.05 to 2.5~\si{\angstrom\per\second} at a base pressure $<3\times10^{-9}$~Torr. Films thickness ranges from 19 to 319~nm and was measured by profilometry, with an error ranging from 10\% to 1\% for the thinnest and thickest films, respectively. Atomic force microscopy was used to correct profilometry results for surface roughness, as described in Ref.~\cite{Jacks2022}. Atomic density of the samples was obtained from the areal density, measured by Rutherford backscattering spectrometry (RBS), and corrected thickness. Resonant RBS and elastic recoil detection analysis were employed to analyze the films for oxygen and hydrogen, respectively. The concentrations of both elements were below the detection limits (0.1~at.\% for oxygen and 0.01~at.\% for hydrogen).

We report specific heat $C_{\text{P}}(T)$, mechanical loss ${Q}^{-1}(T)$, transverse and longitudinal sound velocities $v_t$ and $v_\ell$ measurements of $a$-Si films. $C_{\text{P}}(T)$ was measured from 2 to 300 K using the small-$\Delta\text{T}$ relaxation method in combination with membrane-based nanocalorimeters~\cite{Denlinger1994, Queen2009}, on samples with masses down to 35~ng. The nanocalorimeters used in this work can measure the heat capacities of 30-nm-thick ﬁlms with 2\% absolute accuracy~\cite{Queen2009}. ${Q}^{-1}(T)$ and $v_t$ measurements were performed from 0.3 to 100 K using the anti-symmetric shear mode of double-paddle oscillators at an excitation frequency $f \approx 5500$ Hz~\cite{White1995}. $v_\ell$ was measured at room temperature by a picosecond ultrasonic pump-probe technique~\cite{Lee2005}. A full summary of these results is found in the Supplemental Material~\cite{supplemental}.

We created an $a$-Si atomic model consisting of 1,000 atoms in a cubic cell with side length 27.2~\AA, corresponding to an atomic density of $4.98\times10^{22}$ $\text{at}\,\text{cm}^{-3}$, to gain insight into the distribution of deformation potentials $\gamma_i$. Interatomic interactions were modeled using the classical Tersoff potential for silicon~\cite{Tersoff1988, Tersoff1989}. The $a$-Si structure was generated using classical molecular dynamics (MD) via the melt-quench method. We identified 1,989 TLSs using the bisection and ridge methods~\cite{Billman2017OriginSilica, Jiang2021}. The TLSs were allowed to spatially overlap, with no restrictions on the possible atomic combinations involved. We did not impose upper or lower bounds on asymmetry or interwell tunneling and instead searched for all possible TLSs by relaxing MD trajectories to capture their distributions.

\section{Results and discussion}

\subsection{Thermal properties}
\begin{figure}[]
    \includegraphics[scale=0.95]{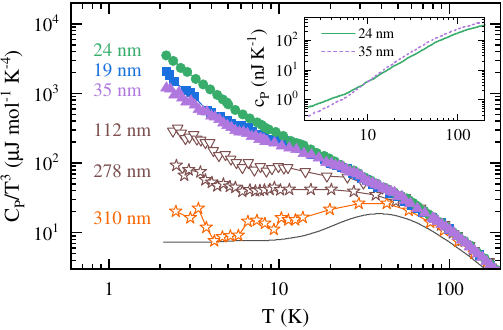}
    \caption{\label{figure1}Specific heat plotted as $C_{\text{P}}/T^3$ versus T of $a$-Si films grown at 50~\degree C with thicknesses of 19~nm (blue squares), 24~nm (green circles), and 35~nm (purple triangles). Open symbols are data from our previous work on $a$-Si films grown at 50~\degree C with thicknesses of 112~nm (brown downward triangles) and 278~nm (brown stars), and at 400~\degree C with a thickness of 310~nm (orange stars)~\cite{Queen2013}. The gray solid line shows c-Si specific heat. Inset: heat capacity $c_{\text{P}}$ versus T of the 24-nm-thick (green solid line) and 35-nm-thick (purple dashed line) $a$-Si films.}
\end{figure}

Figure~\ref{figure1} shows the specific heat of $a$-Si films plotted as $C_{\text{P}}/T^3$ vs T to highlight the linear term in $C_{\text{P}}(T)$ at temperatures below 10 K. Below 50 K, $C_{\text{P}}(T)$ strongly depends on thickness and growth temperature, unlike above 50 K, where it is independent of both. A very large linear term is visible in the thinner films grown at room temperature, which is reduced as thickness or growth temperature increase, approaching that of c-Si. The inset in Fig.~\ref{figure1} shows the heat capacity $c_{\text{P}}(T)$ (extensive quantity; in joules per kelvin) of the 24- and 35-nm-thick $a$-Si films. At high temperature, the thicker film has a larger $c_{\text{P}}(T)$, as expected, but at low temperatures (below 10 K), $c_{\text{P}}(T)$ is significantly \textit{larger} for the thinner film, indicating that it contains more TLSs than the thicker film.

\begin{figure}[]
    \includegraphics[scale=0.95]{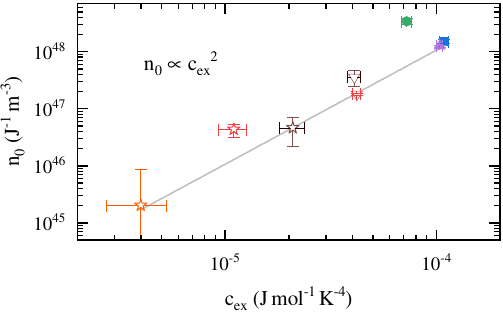}
    \caption{\label{figure2}TLS density $n_0$ as a function of the excess cubic specific heat coefficient $c_{\text{ex}}$. Data are obtained from the results shown in Fig.~\ref{figure1} and are displayed using the same symbol and color code. Two additional data points from Ref.~\cite{Queen2015} are included showing films grown at 200~\degree C with thicknesses of 153~nm (red downward triangle) and 319~nm (red star). The gray line is a power-law fit of the form $n_0 = a\,{c_{ex}}^2$ (see Supplemental Material for details~\cite{supplemental}).}
\end{figure}

We obtain the cubic excess specific heat coefficient $c_{\text{ex}}$ by subtracting the Debye specific heat contribution $c_{\text{D}}$ from the cubic coefficient $c_3$. $c_{\text{D}}$, which is determined from the atomic density and sound velocity values reported in the Supplemental Material~\cite{supplemental}, varies by less than a factor of three with growth temperature and film thickness. In contrast, $c_{\text{ex}}$ shows a much stronger dependence on these parameters, changing by more than an order of magnitude. The proportionality between $n_0$ and $c_{\text{ex}}$, suggested in our previous work~\cite{Queen2013}, is further confirmed by the additional results presented in Fig.~\ref{figure2} and strongly suggest that both are related to the same type of defects, specifically the presence of nanovoids, which lead to both quasi-localized vibrational modes ($c_{\text{ex}}$) and tunneling states ($n_0$). These data fit well the expression $n_0 \propto {c_{ex}}^2$, which suggests a simple geometrical relation between these two observables.

\subsection{Acoustic properties}
\begin{figure}[]
    \centering
    \includegraphics[scale=0.95]{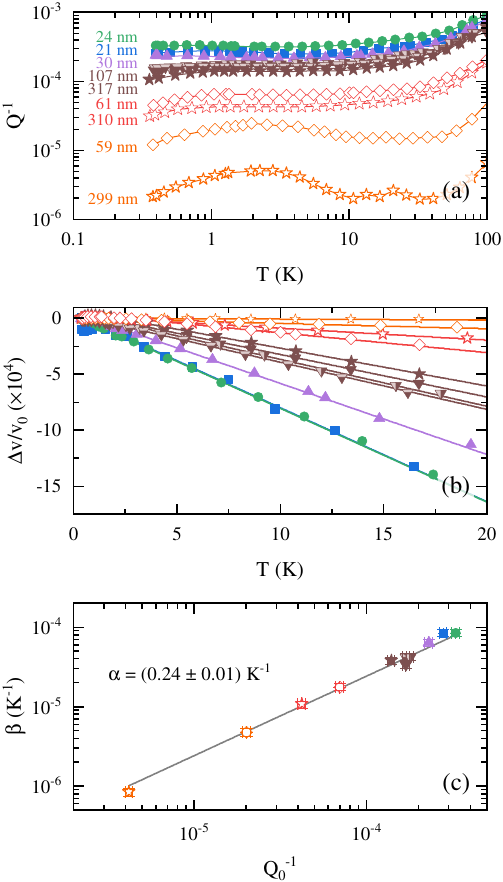}
    \caption{(a) Mechanical loss $Q^{-1}$ as a function of temperature T. (b) Relative sound-velocity change $\Delta v/v_0$ as a function of T. Solid lines are linear fits between 2 and 20 K used to determine $\beta$ as defined in Eq.~\ref{equation5}. (c) $\beta$ as a function of the temperature-independent mechanical loss ${Q_0}^{-1}$. The gray line is a linear fit of the form $\beta = \alpha\, {Q_0}^{-1}$ (see Supplemental Material for details~\cite{supplemental}). Solid symbols correspond to films grown at 50~\degree C with thicknesses of 21~nm (blue squares), 24~nm (green circles), 30~nm (purple upward triangles), $\sim107$~nm (brown downward triangles), and 317~nm (brown stars). Open symbols correspond to films from our previous work grown at 225~\degree C (red) and 425~\degree C (orange), with nominal thicknesses of 60~nm (diamonds) and 300~nm (stars)~\cite{Molina-Ruiz2021}.}
    \label{figure3}
\end{figure}

Figure~\hyperref[figure3]{\ref*{figure3}(a)} shows the mechanical loss $Q^{-1}(T)$, which is an intensive quantity, of various $a$-Si films. In general, ${Q_0}^{-1}$ decreases with increasing growth temperature or thickness, showing the same behavior observed for the $C_{\text{P}}(T)$ results shown in Fig.~\ref{figure1}. As observed for $c_1$ in Fig.~\ref{figure1}, ${Q_0}^{-1}$ increases from the 21- to 24-nm-thick films and decreases for thicker films.

The overall trends in both $C_{\text{P}}(T)$ and $Q^{-1}(T)$ correlate strongly with the atomic density of the $a$-Si films, which increases monotonically with film thickness and exhibits a continuous structural reorganization as the film grows. This means that a thick film does not consist of gradually denser layers, but instead is uniformly denser (see Ref.~\cite{Jacks2022} for a detailed discussion on this topic). Structural relaxation and reorganization during the growth of $a$-Si films produce thicker films with higher atomic density throughout the film and, consequently, an \textit{overall lower} TLS density than thinner films. Viewed in this context, the growth-induced increase in atomic density can be understood as a progression from less stable, defect-rich amorphous states toward more stable, low-defect amorphous states, consistent with the energy-landscape picture introduced above.

Figure~\hyperref[figure3]{\ref*{figure3}(b)} shows $\Delta v/v_0$ at low temperatures. The slope $\beta$ of $\Delta v/v_0$ as a function of temperature decreases for films that are thicker and grown at higher temperatures. White and Pohl collected experimental data from more than 20 different amorphous materials, whose $\beta / {Q_0}^{-1}$ ratio ranged from 0.1 to 1.3~K$^{-1}$~\cite{WhiteJr1996}. For the present work on $a$-Si, Fig.~\hyperref[figure3]{\ref*{figure3}(c)} shows the linear fit of $\beta = \alpha \, {Q_0}^{-1}$, which yields $\alpha = 0.24$~K$^{-1}$, with individual $\beta / {Q_0}^{-1}$ values ranging from 0.20 to 0.30~K$^{-1}$. We note a striking proportionality between $\beta$ and ${Q_0}^{-1}$, spanning over two decades, in which the former arises from thermally activated relaxation of TLSs~\cite{Gilroy1981, Vacher1981}, while the latter originates from tunneling TLSs~\cite{Jackle1972}. This correlation, which constitutes the largest dataset collected on a single material to date, suggests that thermally activated and tunneling relaxation processes may share a common microscopic origin.

\subsection{Determination of the coupling constant \texorpdfstring{$\bm{\gamma}$}{gamma}}
\begin{figure}[]
    \centering
    \includegraphics[scale=1.0]{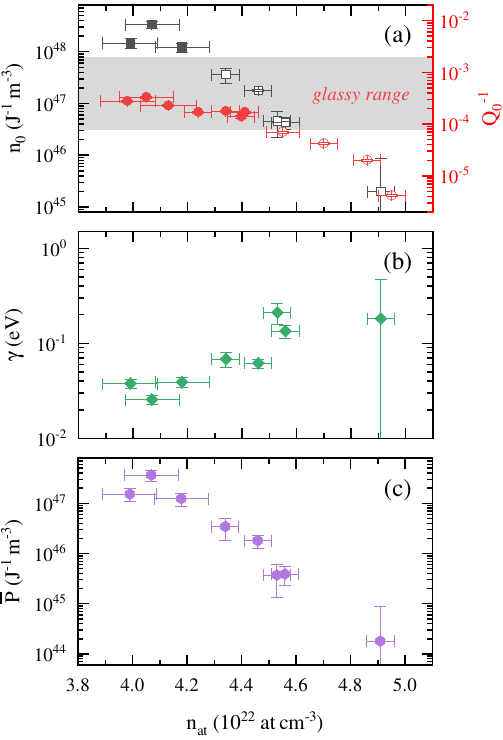}
    \caption{(a) TLS density $n_0$ obtained from specific-heat measurements (squares and black left axis), and temperature-independent mechanical loss ${Q_0}^{-1}$ (circles and red right axis), (b) average coupling constant $\gamma$ obtained from Eq.~\ref{equation6}, and (c) TLS density $\bar{P}$ obtained from Eq.~\ref{equation4}, all represented as a function of atomic density $n_{\text{at}}$. In (a), the open symbols show high density $a$-Si data from Refs.~\citep{Queen2013, Molina-Ruiz2021}, and the gray area labeled \textit{glassy range} highlights the typical range of ${Q_0}^{-1}$ for most glasses.}
    \label{figure4}
\end{figure}

Figure~\hyperref[figure4]{\ref*{figure4}(a)} shows $n_0$ and ${Q_0}^{-1}$ as functions of atomic density $n_{\text{at}}$. $n_0$ increases exponentially with decreasing atomic density, while ${Q_0}^{-1}$ follows the same trend only in the high-density region (above $4.7\times10^{22}$ $\text{at}\,\text{cm}^{-3}$). In the intermediate-density region (from $4.7\times10^{22}$ to $4.4\times10^{22}$ $\text{at}\,\text{cm}^{-3}$), ${Q_0}^{-1}$ levels off in the glassy range. Finally, in the low-density region (below $4.4\times10^{22}$ $\text{at}\,\text{cm}^{-3}$), ${Q_0}^{-1}$ becomes nearly independent of atomic density. Thus, we see that $n_0$ and ${Q_0}^{-1}$ at higher densities are proportional to each other over a decade, while their different behavior is clearly observed in the low-density region.

Determining the TLS density $\bar{P}$ is inherently challenging without reliable knowledge of the coupling constant $\gamma$. Early work experimentally found that, for several bulk amorphous solids, ${\gamma_\alpha}^2/(\rho v_\alpha^2)$ is approximately constant and independent of polarization~\cite{Berret1988}. In this case, Eq.~\ref{equation4} reduces to $Q_0^{-1} = a \bar{P}$, with $a$ constant. By contrast, determining $\bar{P}$ from specific-heat measurements using Eqs.~\ref{equation2} and \ref{equation3} is only logarithmically dependent on $\gamma$. As a result, even small uncertainties in $\gamma$ strongly affect the value of $\bar{P}$ inferred from acoustic properties, while the corresponding uncertainty in $\bar{P}$ obtained from specific heat remains minimal. Fig.~\hyperref[figure4]{\ref*{figure4}(a)} shows that $\bar{P} \propto Q_0^{-1}$~\cite{Berret1988} is incompatible with $\bar{P} \propto n_0$ derived from Eq.~\ref{equation2}.

The experimental determination of $\gamma$ can be approached by (i) combining acoustic attenuation and dispersion measurements, (ii) TLS relaxation time measurements, or (iii) combining acoustic and thermal measurements. In this paper, we measure both $C_{\text{P}}$ and $Q^{-1}$ on the same materials and obtain the effective transverse coupling constant $\gamma$ by combining Eqs.~\ref{equation2} and~\ref{equation4} using the expression
\begin{equation}
    \frac{2 n_0}{\ln{\left( \frac{4t}{\tau_\text{min}} \right)}} = \frac{2}{\pi} \frac{\rho v^2 Q_0^{-1}}{\gamma^2}.
    \label{equation6}
\end{equation}
The values of $\gamma$ derived from Eq.~\ref{equation6}, solved numerically by an iterative method at $\text{T} = 2$~K, are shown in Fig.~\hyperref[figure4]{\ref*{figure4}(b)} as a function of atomic density. Within the STM, $\gamma$ is treated as a single material parameter; in practice, however, experimentally extracted values should be regarded as effective averages whose precise interpretation may depend on an underlying distribution of deformation potentials $\gamma_i$. We find that $\gamma$ varies from 26 to 211 meV, all significantly lower than the $\sim 1$ eV value previously reported for $a$-Si from acoustic measurements of the temperature at which $\Delta v / v_0$ crosses over from resonant to relaxation-dominated behavior~\cite{Fefferman2017}. Using Eq.~\ref{equation4}, we then extract the TLS density $\bar{P}$, shown in Fig.~\hyperref[figure4]{\ref*{figure4}(c)}, which decreases exponentially by three orders of magnitude with increasing atomic density.

We emphasize that the values of $\gamma$ and $\bar{P}$ reported here are obtained self-consistently within the STM by combining independent measurements of $n_0$ and ${Q_0}^{-1}$. As noted above, these quantities should be interpreted as effective parameters within a model that assumes a single coupling constant, representing inferred averages rather than directly measured microscopic quantities. However, their systematic evolution with atomic density is directly constrained by the experimental observables. In particular, the measured increase in $n_0$ together with the nearly constant ${Q_0}^{-1}$ necessarily implies a variation of the coupling constant $\gamma$. The observed anti-correlation between $\gamma$ and $\bar{P}$ is therefore not an artifact of parameter fitting, but a direct consequence of the measured thermal and acoustic properties of the films.

Each experimental technique probes TLSs within a specific relaxation-time window, bounded by $\tau_{\min}$ and $\tau_{\max}$. Because $\tau^{-1} \propto \gamma^{2}$, the upper bound $\tau_{\max}$ is set by the measurement timescale and corresponds to the smallest deformation potentials $\gamma_{\min}$ accessible to a given experiment, whereas $\tau_{\min}$ reflects the fastest-relaxing TLSs and is governed by $\gamma_{\max}$, determined by microscopic parameters such as the attempt frequency and the distribution of barrier heights~\cite{Black1978}. In specific-heat measurements, $n_0$ reflects TLSs with relaxation times between $\tau_{\min}$ and $\tau_{\max} \approx t \approx 10$~ms~\cite{Denlinger1994}. In contrast, mechanical-loss measurements at frequency $f$ probe TLSs within the narrow relaxational window around $\tau \approx (2 \pi f)^{-1} \approx 30~\upmu$s. The effective coupling constant $\gamma$ inferred from combined specific-heat and mechanical-loss measurements is therefore lower than that obtained from acoustic measurements alone, because longer measurement times preferentially access TLSs with smaller $\gamma_i$.

Historically, discrepancies between TLS densities inferred from specific-heat and acoustic measurements were often interpreted as evidence that specific heat is sensitive to additional low-energy excitations beyond standard TLSs~\cite{Hunklinger1975, Lasjaunias1975}. Several observations argue against that interpretation in the present $a$-Si films. First, specific-heat measurements performed in magnetic fields up to 8 T show no field dependence of the linear term, excluding an electronic origin~\cite{Queen2013}. Second, both the specific-heat and acoustic signatures decrease systematically with increasing atomic density and are nearly suppressed in the highest-density samples, indicating a common defect origin. Third, our previous structural study identified a direct correlation between TLS and nanovoid densities in $a$-Si, linking the low-energy excitations to undercoordinated motifs near nanovoids rather than unrelated excess states~\cite{Jacks2022}. Together, these observations indicate that the discrepancy arises primarily from distributed deformation potentials rather than from an additional population of non-TLS excitations.

\subsection{The distributed deformation potentials \texorpdfstring{$\bm{\gamma_i}$}{gamma_i}}
\begin{figure}[]
    \centering
    \includegraphics[scale=0.95]{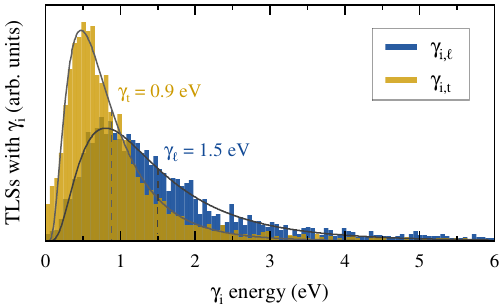}
    \caption{Atomic model calculations of the number of TLSs with deformation potentials $\gamma_i$ as a function of their energy, showing the shape of their statistical distribution for $a$-Si modeled with the Tersoff potential. The longitudinal $\gamma_{i,\ell}$ (blue) and transverse $\gamma_{i,t}$ (yellow) components are shown separately. The gray curves are log-normal fits (see Supplemental Material for details~\cite{supplemental}). Dashed vertical lines indicate the effective coupling constant $\gamma_\alpha$ estimated as the arithmetic mean of each simulated distribution.}
    \label{figure5}
\end{figure}

The deformation potentials for the longitudinal $\gamma_{i,\ell}$ and transverse $\gamma_{i,t}$ polarizations, shown in Fig.~\ref{figure5}, were calculated independently from the derivative of the TLS asymmetry $\Delta_i$ with respect to the local strain tensor component $\varepsilon_\textrm{mn}$. The resulting deformation potentials are well described by log-normal distributions, as shown by the fits in Fig.~\ref{figure5}. From these distributions, we obtain maximum deformation potentials $\gamma_{\ell,\text{max}} = 6.0$~eV and $\gamma_{t,\text{max}} = 5.3$~eV, defined such that 99.95\% of the TLSs identified in the atomic model (all but one) have lower deformation-potential values.

The log-normal distribution obtained from our atomistic simulations differs substantially from previously proposed non-uniform distributions of TLS--phonon coupling strengths. In particular, Carruzzo and Yu proposed a distribution arising from the assumption that the elastic dipole moments associated with the two configurations of a TLS have equal magnitudes but random relative orientations, resulting in a distribution that increases linearly with $\gamma_i$ and is bounded by a sharp upper cutoff~\cite{Carruzzo2020}. Burin et al. proposed a different distribution, based on the statistical properties of the elastic coupling tensor, to account for the subset of TLSs with exceptionally weak phonon coupling~\cite{Burin2013}. In contrast, the log-normal distribution emerges directly from our atomistic simulations and consistently describes the effective TLS parameters inferred from thermal and acoustic measurements, as discussed below.

The effective value of $\gamma$ obtained from a measurement depends on the range of TLS relaxation times, and therefore deformation potentials, sampled by that technique. Equivalently, the smaller the minimum deformation potential $\gamma_{\min}$ probed experimentally, the smaller the inferred effective coupling constant $\gamma$. Although the precise characteristics of the distribution depend on the specifics of the atomic model and may not quantitatively match experimental data, this broad, non-uniform distribution is likely a robust and realistic representation of the deformation potential distributions in amorphous materials.

We now examine what Fig.~\ref{figure4} implies about the relationship between the TLS density $\bar{P}$, the average coupling constant $\gamma$, and the underlying distribution of deformation potentials $\gamma_i$. Figure~\ref{figure4} shows that as the atomic density decreases, both $\bar{P}$ and $n_0$ increase approximately exponentially, while the average coupling constant $\gamma$ decreases in such a way that the mechanical-loss plateau ${Q_0}^{-1}$ remains nearly constant.

\begin{figure}[]
    \centering
    \includegraphics[scale=0.95]{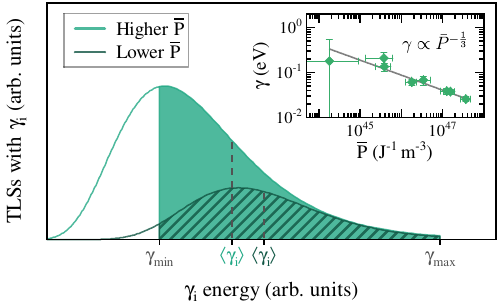}
    \caption{Schematic illustration of the distribution of deformation potentials $\gamma_i$ of two different $a$-Si samples with different TLS densities $\bar{P}$. The differences between the two distributions provide an explanation for the experimental results of Fig.~\ref{figure4}. For a sample with a higher $\bar{P}$, the distribution has a larger area under the curve (solid region). A reduction in $\bar{P}$ accompanied by a change in the distribution shape and/or a shift of its center toward larger $\gamma_i$ values (striped region) results in an increased effective coupling constant $\gamma$. Inset: effective coupling constant $\gamma$ as a function of TLS density $\bar{P}$. The gray line is a power-law fit of the form $\gamma = b\,\bar{P}^{-1/3}$ (see Supplemental Material for details~\cite{supplemental}).}
    \label{figure6}
\end{figure}

An increase in the total number of TLSs, corresponding to a larger integrated area under the distribution, must be accompanied by either a shift of the distribution toward smaller $\gamma_i$ values, a change in distribution shape, or both in order to account for the observed decrease in $\gamma$ with decreasing atomic density. This scenario is illustrated schematically in Fig.~\ref{figure6}, where the distribution associated with higher $\bar{P}$ is shifted toward lower $\gamma_i$, resulting in a smaller effective coupling constant $\gamma$, whereas the distribution corresponding to lower $\bar{P}$ is centered at larger $\gamma_i$, yielding a larger $\gamma$. Physically, such a shift is reasonable: smaller deformation potentials $\gamma_i$ imply that a given local strain $\varepsilon_\textrm{mn}$ produces a smaller change in the TLS asymmetry $\Delta_i$, leading to weaker effective coupling to phonons. This behavior is directly reflected in Figs.~\hyperref[figure4]{\ref*{figure4}(b)} and \hyperref[figure4]{\ref*{figure4}(c)}: with decreasing atomic density, associated with a higher concentration of nanovoids, the TLS density $\bar{P}$ increases and the coupling constant $\gamma$ decreases. Therefore, $a$-Si films with different TLS densities must exhibit $\gamma_i$ distributions that differ not only in total weight, but also in their central tendency and/or in the relative population of TLSs as a function of $\gamma_i$.

\subsection{Implications for the standard tunneling model}
Figure~\hyperref[figure6]{\ref*{figure6} inset} shows the coupling constant $\gamma$ plotted against the TLS density $\bar{P}$, revealing an inverse dependence $\gamma \propto \bar{P}^{-1/3}$. This scaling accounts for the saturation of $Q^{-1}$ within the universal glassy range even as $n_0$ continues to increase exponentially with decreasing atomic density. One possible interpretation is that, as the density of strongly coupled TLSs increases, TLS--TLS interactions renormalize their coupling to phonons and limit the growth of acoustic dissipation, consistent with the interaction-based picture of Yu and Leggett~\cite{Yu1988} and the self-interacting TLS model of Carruzzo and Yu~\cite{Carruzzo2020}. In this view, the observed scaling $\gamma \propto \bar{P}^{-1/3}$ can be understood as a macroscopic manifestation of interaction-induced renormalization of the TLS--phonon coupling, such that the increase in $\bar{P}$ is compensated by a reduction in the effective $\gamma$. In this framework, the growth of $\bar{P}$ naturally limits the increase in ${Q_0}^{-1}$, while $n_0$ may continue to evolve independently. The present data, however, do not uniquely distinguish this mechanism from alternative interpretations based on a redistribution of deformation potentials within the TLS population.

A possible microscopic interpretation of the observed anti-correlation between $\gamma$ and $\bar{P}$ may be related to the structural origin of TLSs in $a$-Si~\cite{Jacks2022}. In the STM, TLSs arise from atoms or groups of atoms moving between two configurations differing in energy by an asymmetry $\Delta_i$. The deformation potential $\gamma_{i,\text{mn}} \propto \partial \Delta_i / \partial \varepsilon_\text{mn}$ quantifies how $\Delta_i$ responds to an applied elastic strain $\varepsilon_\text{mn}$. TLSs whose asymmetry is dominated by local configurational disorder may respond less strongly to an externally applied elastic strain and therefore exhibit smaller deformation potentials. Highly asymmetric double-well configurations may also be less stable during growth, as subsequent local rearrangements can transform them into single-well configurations and eliminate the corresponding TLSs. During film growth under conditions known to suppress TLS formation, such as those producing higher atomic density and reduced disorder~\cite{Jacks2022}, these weakly coupled TLSs may be preferentially eliminated. As a result, the remaining TLSs exhibit, on average, larger deformation potentials, leading to an increase in the coupling constant $\gamma$ (Fig.~\hyperref[figure4]{\ref*{figure4}(b)}) as the overall TLS density $\bar{P}$ decreases (Fig.~\hyperref[figure4]{\ref*{figure4}(c)}).

Beyond its application to thermal and acoustic measurements in other amorphous solids, the present framework may also be relevant to discrepancies between acoustic and dielectric measurements reported in earlier studies~\cite{Rogge1997, Natelson1998, Classen2000, Molina-Ruiz2021}, as well as to approaches that consider a frequency-dependent TLS density $\bar{P}$ to predict noise in superconducting resonators and the temperature dependence of TLS dephasing in phase qubits~\cite{Faoro2012, Faoro2015}. The apparent frequency dependence of $\bar{P}$ may arise from a distributed TLS--phonon coupling constant. More generally, a broad, non-uniform distribution of deformation potentials and dipole moments may contribute to these discrepancies because different experimental techniques weight the TLS population differently.

The finding that the deformation potentials $\gamma_i$ of a material are broadly and non-uniformly distributed in energy has significant implications, requiring a statistical reinterpretation of the coupling parameters within the STM. The results presented here show that the coupling constant $\gamma$, traditionally extracted from dissipation or acoustic attenuation measurements, does not represent the arithmetic mean of the deformation potentials $\langle \gamma_i \rangle$. Instead, because these experimental quantities scale with ${\gamma_i}^2$, the experimentally inferred values correspond to the square root of the second moment $\sqrt{\langle {\gamma_i}^2 \rangle}$. Relaxation rates scale as ${\tau_i}^{-1} \propto {\gamma_i}^2$, and since for non-uniform distributions $\langle {\gamma_i}^2 \rangle \neq \langle \gamma_i \rangle^2$, the average relaxation rate of an ensemble of TLSs is written as $\langle {\tau_i}^{-1} \rangle \propto \langle {\gamma_i}^2 \rangle$ rather than $\langle \gamma_i \rangle^2$. Similarly, the minimum relaxation time $\tau_{\min}$ corresponds to the fastest-relaxing TLS in the ensemble, and therefore to the largest coupling constant $\gamma_{\max}$, which implies ${\tau_{\min}}^{-1} \propto {\gamma_{\max}}^2$. Further details on the statistical treatment of the deformation potentials and their distribution moments are provided in the Supplemental Material~\cite{supplemental}.

This reinterpretation of $\tau_{\min}$ modifies the analysis used to extract $\gamma$ and, consequently, $\bar{P}$, requiring Eq.~\ref{equation3} to be rewritten as
\begin{equation}
    {\tau_\text{min}}^{-1} \approx \left( \frac{{\gamma_{\text{max}}}^2}{v^5} \right) \frac{2.3{k_B}^3 T^3}{\pi \rho \hbar^4},
    \label{equation7}
\end{equation}
to reflect the dependence of ${\tau_{\min}}^{-1}$ on $\gamma_{\max}$ rather than on $\gamma$. This also affects the determination of $\gamma$ from Eq.~\ref{equation6}, where the logarithmic term is a function of $\gamma_{\max}$, a quantity that is always larger than the average coupling constant $\gamma$. Because $\gamma_{\max}$, or $\tau_{\min}$, are difficult to measure directly, in Eq.~\ref{equation6} we used $\tau_{\min}(\gamma)$, from Eq.~\ref{equation3}, instead of $\tau_{\min}(\gamma_{\max})$, from Eq.~\ref{equation7}, leading to a small but systematic underestimation of the inferred $\gamma$ values shown in Figs.~\hyperref[figure4]{\ref*{figure4}(b)} and~\hyperref[figure6]{\ref*{figure6} inset}. The underestimation of $\gamma$ depends on the ratio $\tfrac{\gamma_{\max}}{\gamma}$: for instance, our simulations shown in Fig.~\ref{figure5} indicate $\gamma_t = 0.9$ eV and $\gamma_{t,\max} = 5.3$~eV, and therefore, $\tfrac{\gamma_{t,\max}}{\gamma_t} = \tfrac{5.3}{0.9} \approx 6$, corresponding to a $\sim11\%$ underestimation of $\gamma$, increasing the range of $26-211$~meV, shown in Fig.~\hyperref[figure4]{\ref*{figure4}(b)}, to $29-235$~meV. This underestimation will always remain modest because $\gamma_{\max}$ enters only through a logarithm.

\section{Conclusions}
The TLS density $n_0$ of amorphous silicon varies by more than three orders of magnitude with atomic density, while ${Q_0}^{-1}$ exhibits only modest variation and saturates within the universal glassy range. This divergence demonstrates that the TLS--phonon coupling constant $\gamma$ cannot be treated as a fixed material parameter, but instead varies with atomic structure. The increase in TLS density with decreasing atomic density further supports the role of structural motifs near nanovoids as the microscopic origin of TLSs in $a$-Si.

The observed lack of proportionality between $n_0$ and ${Q_0}^{-1}$ resolves the long-standing discrepancy between TLS densities extracted from thermal and acoustic measurements. We show that this discrepancy does not arise from a breakdown of the STM itself, but from the assumption of a single coupling constant. Instead, $\gamma$ represents an effective average over a broad distribution of deformation potentials $\gamma_i$, with different experimental techniques probing different moments and regions of this distribution.

The combined experimental and computational results indicate that a broad, non-uniform distribution of deformation potentials, well described by a log-normal form, provides a consistent statistical framework for interpreting both thermal and acoustic measurements. This picture reframes the STM in terms of the moments of the $\gamma_i$ distribution rather than a single coupling parameter. The observed inverse scaling $\gamma \propto \bar{P}^{-1/3}$ further suggests a mechanism for the long-seen universal values of ${Q_0}^{-1}$ within the glassy range: increases in TLS density are compensated by a reduction in the effective TLS--phonon coupling, which may reflect TLS--TLS interactions, changes in the distribution of deformation potentials, or a combination of both effects that cannot be distinguished with the present data.

Finally, we extend and significantly strengthen the experimental evidence for two correlations not yet explained theoretically: one connecting tunneling TLSs to excess vibrational states, and another connecting tunneling TLSs to thermally activated processes. These findings point to a deeper connection between tunneling, vibrational excitations, and relaxation mechanisms in amorphous solids.

By recognizing that the TLS--phonon coupling is governed by an underlying distribution of deformation potentials, this work establishes a statistical framework that reconciles thermal and acoustic measurements of low-temperature excitations in amorphous silicon. More broadly, this perspective provides a route to re-examine long-standing discrepancies in TLS densities reported for other disordered solids and to develop microscopic theories that account for the distributed coupling between tunneling states and phonons.

\begin{acknowledgments}
The authors thank M. Sushant and D. G. Cahill for longitudinal sound velocity measurements, and H. Carruzzo and C. Yu for valuable discussions. This work was supported by the U.S. National Science Foundation under Grants No. DMR-1809498, DMR-2414027 and PHY-2430436, the Gordon and Betty Moore Foundation under Grant No. 6793, and the Office of Naval Research.
\end{acknowledgments}

\bibliography{references}

\end{document}


\title{\underline{Supplemental Material}\\~\\Distributed coupling of two-level systems to phonons governs glassy low-temperature behavior\\~\\}

\author{M. Molina-Ruiz\orcidA{}}
\email[Corresponding author: ]{manelmolinaruiz@gmail.com}
\affiliation{Department of Physics, University of California, Berkeley, California 94720, USA}

\author{T. J. Dauer}
\affiliation{Department of Physics, University of California, Berkeley, California 94720, USA}

\author{H. C. Jacks}
\altaffiliation[Present address: ]{Department of Physics, California Polytechnic University, San Luis Obispo, California 93407, USA}
\affiliation{Department of Physics, University of California, Berkeley, California 94720, USA}

\author{M. R. Abernathy\orcidD{}}
\altaffiliation[Present address: ]{The Johns Hopkins University Applied Physics Laboratory, Laurel, MD, 20723}
\affiliation{Naval Research Laboratory, Code 7130, Washington, DC 20375, USA}

\author{T. H. Metcalf\orcidE{}}
\affiliation{Naval Research Laboratory, Code 7130, Washington, DC 20375, USA}

\author{X. Liu\orcidF{}}
\affiliation{Naval Research Laboratory, Code 7130, Washington, DC 20375, USA}

\author{J. Jiang\orcidH{}}
\affiliation{Department of Physics, Northeastern University, Boston, Massachusetts 02115, USA}

\author{H.-P. Cheng\orcidI{}}
\affiliation{Department of Physics, Northeastern University, Boston, Massachusetts 02115, USA}

\author{F. Hellman\orcidG{}}
\affiliation{Department of Physics, University of California, Berkeley, California 94720, USA}

\date{\today}

\maketitle

\vspace{1.0 cm}

\subsection{The relaxation time \texorpdfstring{$\bm{\tau}$}{tau} of two-level systems}

In the standard tunneling model (STM), each two-level system (TLS) is described as resulting from an atom, or group of atoms, tunneling between two nearly degenerate configurations separated by an energy barrier. In its simplest representation, the $i$-th TLS is described by the Hamiltonian
\begin{equation}
H_i = \frac{1}{2}\left(\Delta_i \sigma_z + \Delta_{0,i} \sigma_x\right),
\label{equationTLSHamiltonian}
\end{equation}
where $\Delta_i$ is the asymmetry energy between the two configurations, $\Delta_{0,i}$ is the tunneling splitting energy, and $\sigma_z$ and $\sigma_x$ are the Pauli matrices. The energy splitting of the $i$-th TLS is then given by
\begin{equation}
E_i = \sqrt{\Delta_i^2+\Delta_{0,i}^2}.
\label{equationTLSEnergy}
\end{equation}
At temperatures below 2 K, the STM assumes that the dominant relaxation mechanism of TLSs is a one-phonon process~\cite{Jackle1972, Black1978}. Using Fermi's Golden Rule, the relaxation rate of the $i$-th TLS can be written as
\begin{equation}
{\tau_i}^{-1} = \left( \frac{{\gamma_{i,\ell}}^2}{{v_{\ell}}^5} + \frac{2{\gamma_{i,t}}^2}{{v_t}^5} \right) \left( \frac{\Delta_{0,i}}{E_i} \right)^2 \frac{E_i^3}{2 \pi \rho \hbar^4} \coth{\left(\frac{E_i}{2 k_{\text{B}} T}\right)},
\label{equationtau}    
\end{equation}
where subscripts $\ell$ and $t$ denote the longitudinal and transverse phonon polarizations, $\gamma_{i,\ell}$ and $\gamma_{i,t}$ are the corresponding TLS deformation potentials, $v_{\ell}$ and $v_t$ are the sound velocities, $\rho$ is the mass density, $\hbar$ is the reduced Planck constant, $k_{\text{B}}$ is the Boltzmann constant, and $T$ is the temperature.

Other relaxation mechanisms can also contribute outside the low-temperature one-phonon regime. These include two-phonon processes~\cite{Doussineau1980}, which become relevant above approximately 2~K, electron-assisted tunneling~\cite{Golding1978}, which occurs in conducting materials, and thermally activated relaxation~\cite{Gilroy1981, Vacher1981}, which becomes relevant when transitions occur by overcoming energy barriers rather than by tunneling. Thermally activated relaxation is relevant at higher temperatures, contributing to both mechanical loss and relative sound-velocity change at different temperatures. Mechanical loss and sound-velocity change weight the TLS relaxation-time distribution differently because they correspond to the dissipative and dispersive parts of the elastic response, respectively. As a result, the thermally activated contribution becomes experimentally apparent in different temperature ranges: in the present work (for $a$-Si and at the measurement frequency used), above 10~K for mechanical loss and above 2~K for the relative sound-velocity change.

\subsubsection*{The minimum and maximum TLS relaxation rates}
As seen from Eq.~\ref{equationtau}, the relaxation times of an ensemble of TLSs range from a minimum value $\tau_{\min}$, corresponding to the fastest-relaxing and highly symmetric TLSs, to arbitrarily long times for highly asymmetric TLSs. Because experimental techniques probe only a finite time window, they are sensitive only to TLSs with relaxation times shorter than the measurement timescale $t$. We therefore define the maximum experimentally accessible relaxation time as $\tau_{\max} \equiv t$. Symmetric double-well configurations with $(\Delta_{0,i} / E_i) = 1$ exhibit the shortest relaxation times, whereas highly asymmetric double-well configurations with $(\Delta_{0,i} / E_i) \rightarrow 0$ relax very slowly. In many experiments, including the specific-heat and mechanical-loss measurements presented in this work, the main contribution comes from TLSs with energy splitting $E_i \approx k_{\text{B}} T$, which are thermally active and equilibrate with the phonon bath.

For the fastest-relaxing TLSs in the ensemble, $E_i\approx k_{\text{B}}T$ with $\Delta_{0,i} = E_i$, so that $(\Delta_{0,i} / E_i)^2{E_i}^3 = {E_i}^3 \approx {k_{\text{B}}}^3 T^3$. Under these conditions, the maximum relaxation rate, corresponding to the minimum relaxation time $\tau_\text{min}$, is given by
\begin{equation}
{\tau_\text{min}}^{-1} \approx \left( \frac{{\gamma_{i,\ell}}^2}{{v_{\ell}}^5} + \frac{2{\gamma_{i,t}}^2}{{v_t}^5} \right) \frac{{k_{\text{B}}}^3 T^3}{2 \pi \rho \hbar^4} \coth{\left(\frac{1}{2}\right)}.
\label{equationtaumin1}
\end{equation}
Equation~\ref{equationtaumin1} is written at the microscopic level for an individual TLS with deformation-potential components $\gamma_{i,\ell}$ and $\gamma_{i,t}$. To connect this expression with the phenomenological STM quantities used in experiments, the microscopic couplings are replaced by effective polarization-dependent coupling constants, $\gamma_{\ell}$ and $\gamma_t$, which represent averages over the TLS population sampled by the measurement. The following simplification therefore should be understood as a macroscopic approximation for the ensemble-averaged relaxation rate, rather than as an identity that applies to each individual TLS. Using $v_{\ell} \approx 1.79\,v_t$, experimentally obtained for many amorphous solids and specifically measured for amorphous silicon over a range of growth conditions~\cite{Molina-Ruiz2021}, together with the phenomenological relation $\gamma_{\ell}^2 \approx 2.5\,\gamma_t^2$ obtained from acoustic measurements on several amorphous solids~\cite{Berret1988}, Eq.~\ref{equationtaumin1} can be written in terms of the effective transverse coupling as
\begin{equation}
{\tau_\text{min}}^{-1} \approx \left( \frac{{\gamma_t}^2}{{v_t}^5} \right) \frac{2.3 {k_{\text{B}}}^3 T^3}{\pi \rho \hbar^4}.
\label{equationtaumin2}
\end{equation}
In the conventional STM treatment, this effective coupling constant is treated as a single material parameter, so the microscopic deformation potentials $\gamma_i$ are implicitly replaced by the effective coupling constant $\gamma$. However, since the deformation potentials are broadly and non-uniformly distributed, as discussed in the manuscript, the fastest-relaxing TLSs are governed by the largest deformation potentials in the distribution. The corresponding expression for the maximum relaxation rate is therefore
\begin{equation}
{\tau_\text{min}}^{-1} \approx \left( \frac{{\gamma_{t,\text{max}}}^2}{{v_t}^5} \right) \frac{2.3 {k_{\text{B}}}^3 T^3}{\pi \rho \hbar^4},
\label{equationtaumin3}
\end{equation}
where $\gamma_{t,\text{max}}$ is the maximum transverse deformation potential in the distribution.

For the slowest TLSs accessible within a given experiment, $E_i\approx k_{\text{B}}T$ with $\Delta_{0,i} \ll E_i$, so that $(\Delta_{0,i} / E_i)^2{E_i}^3 \approx {\Delta_{0,i}}^2 k_{\text{B}} T$. Then replacing the deformation potentials by the effective coupling constants in Eq.~\ref{equationtau} gives the minimum experimentally accessible relaxation rate
\begin{equation}
{\tau_\text{max}}^{-1} = \frac{1}{t} \approx \left( \frac{{\gamma_{\ell}}^2}{{v_{\ell}}^5} + \frac{2{\gamma_t}^2}{{v_t}^5} \right) \frac{{\Delta_{0,i}}^2 k_{\text{B}} T}{2 \pi \rho \hbar^4} \coth{\left(\frac{1}{2}\right)} \approx \left( \frac{{\gamma_t}^2}{{v_t}^5} \right) \frac{2.3 {\Delta_{0,i}}^2 k_{\text{B}} T}{\pi \rho \hbar^4}.
\label{equationtaumax1}
\end{equation}

When the deformation potentials are broadly and non-uniformly distributed, the slowest TLSs that remain experimentally accessible are governed by the smallest accessible deformation potentials together with the tunneling splitting of those TLSs. Then the corresponding expression for the minimum relaxation rate becomes
\begin{equation}
{\tau_\text{max}}^{-1} \approx \left( \frac{{\gamma_{t,\text{min}}}^2}{{v_t}^5} \right) \frac{2.3 {\Delta_{0,\text{s}}}^2 k_{\text{B}} T}{\pi \rho \hbar^4},
\label{equationtaumax2}
\end{equation}
where $\gamma_{t,\text{min}}$ is the minimum transverse deformation potential accessible within the experimental time window, and $\Delta_{0,\text{s}}$ is the tunneling splitting of the slowest experimentally accessible TLSs.

From Eq.~\ref{equationtaumin3}, $\tau_\text{min}$ can be estimated from experimental and material parameters once $\gamma_{t,\text{max}}$ is known. In contrast, Eq.~\ref{equationtaumax2} cannot be used to determine $\tau_\text{max}$ directly because $\Delta_{0,\text{s}}$ is not known. In practice, $\tau_\text{max}$ is set by the longest relaxation time accessible to the experimental technique, approximately 10~ms for specific-heat measurements and 30~$\upmu$s for mechanical-loss measurements in this work.

\vspace{0.5 cm}

\subsection{Statistical treatment of the deformation potentials \texorpdfstring{$\bm{\gamma_i}$}{gamma_i} in the standard tunneling model}

In the conventional treatment of the STM, the microscopic deformation potentials $\gamma_i$ associated with individual TLSs are replaced by a single effective coupling constant $\gamma$. This approximation is equivalent to assuming that all TLSs have the same coupling strength, so that $\gamma_i=\gamma$ for every TLS and therefore $\langle \gamma_i \rangle=\gamma$. In this work, we show that the deformation potentials $\gamma_i$ are instead broadly and non-uniformly distributed, with atomistic simulations supporting an approximately lognormal form. This result implies that STM quantities that depend on the TLS--phonon coupling must be interpreted statistically.

For a distribution of deformation potentials described by the probability density function $f(\gamma_i)$, normalized as
\begin{equation}
\int_{\gamma_{\min}}^{\gamma_{\max}} f(\gamma_i) \, d\gamma_i = 1,
\label{equationprobability1}
\end{equation}
the minimum and maximum deformation potentials are denoted by $\gamma_{\min}$ and $\gamma_{\max}$, respectively. The $n$-th raw moment of the distribution is then
\begin{equation}
\langle {\gamma_i}^n \rangle = \int_{\gamma_{\min}}^{\gamma_{\max}} {\gamma_i}^n f(\gamma_i) \, d\gamma_i.
\label{equationprobability2}
\end{equation}

Different STM expressions involve different statistical moments of the $\gamma_i$ distribution, depending on the physical process being described. The first raw moment is the arithmetic mean, $\langle \gamma_i \rangle$. The second raw moment, $\langle {\gamma_i}^2 \rangle$, defines the root-mean-square coupling $\gamma_{\mathrm{rms}} = \sqrt{\langle {\gamma_i}^2 \rangle}$. For a non-uniform distribution, $\gamma_{\mathrm{rms}} \neq \langle \gamma_i \rangle$. These moments enter the STM in different ways:

\begin{enumerate}[label=\alph*.]
    \item \textit{First moment $\langle \gamma_i \rangle$.} The first moment applies when the TLS--phonon coupling enters linearly, such as in strain-induced shifts of TLS asymmetry energies. For example, for a uniform applied strain $\varepsilon_{mn}$, the average shift of the TLS asymmetry is proportional to $\langle \gamma_i \rangle \varepsilon_{mn}$.

    \item \textit{Second moment $\langle {\gamma_i}^2 \rangle$.} The second raw moment applies when the physical process depends on transition probabilities or energy-transfer rates, because the coupling enters quadratically. Therefore, rate-type quantities such as relaxation rates, acoustic attenuation, mechanical loss, and phonon scattering should involve $\langle {\gamma_i}^2 \rangle$, or equivalently ${\gamma_{\mathrm{rms}}}^2$, rather than $\langle \gamma_i \rangle^2$. Using $\langle \gamma_i \rangle^2$ instead of $\langle {\gamma_i}^2 \rangle$ would systematically underestimate these rates and loss coefficients for a broad and non-uniform distribution.
\end{enumerate}

Extremal quantities also enter the relaxation-time window probed by experimental measurements. The minimum relaxation time $\tau_{\min}$ corresponds to the fastest-relaxing TLSs and is therefore governed by the largest deformation potential in the distribution, $\gamma_{\max}$, giving ${\tau_{\min}}^{-1} \propto {\gamma_{\max}}^2$ (see Eq.~\ref{equationtaumin3}). Conversely, the maximum experimentally accessible relaxation time $\tau_{\max}$ corresponds to the slowest TLSs that can equilibrate within the measurement timescale and is governed by the smallest accessible deformation potentials, as described by Eq.~\ref{equationtaumax2}.

Because $\gamma_{\max}$ is difficult to determine experimentally, the analysis in the manuscript uses an effective coupling constant $\gamma$ in the logarithmic factor involving $\tau_{\min}$. This approximation introduces a systematic underestimation of the inferred effective $\gamma$, whose magnitude depends on the ratio $\gamma_{\max}/\gamma$, as discussed in the manuscript. Because this correction enters only through a logarithm, the resulting underestimation remains small; it is approximately $11\%$ for the simulated ratio $\gamma_{t,\max}/\gamma_t \approx 6$.

\vspace{1.0 cm}

\subsection{Parameters of fits reported in various figures}

\begin{itemize}
    \item[$\diamond$] \underline{Figure 2.} Data were fit to a power-law function of the form $n_0 = a\,{c_{ex}}^2$ using instrumental weighting based on experimental uncertainties. The data point corresponding to the 24-nm-thick $a$-Si film exhibits a strong deviation from the fit, likely due to strain buildup prior to the critical thickness threshold~\cite{Jacks2022}, and was therefore excluded from the final regression analysis as a statistical outlier. The fit to the remaining seven data points yields $a = (1.07 \pm 0.04) \times 10^{56}$ \si{\mole\kelvin\tothe{4}\per\square\joule\per\cubic\meter}, adjusted R-squared adj-$R^2 = 0.98$, indicating that the model accounts for 98\% of the variance in the data, and reduced chi-square ${\chi_\nu}^2 = 3.71$, which exceeds the ideal value of $\sim1$. We note that including the 24-nm-thick film in the fit produces a ${\chi_\nu}^2 = 9.72$, while $a$ and adj-$R^2$ do not change significantly. The ${\chi_\nu}^2 = 3.71$, still far from 1, suggests that the scatter in the residuals is greater than what would be expected from the estimated measurement errors alone. We attribute this excess scatter to an underestimation of the error bars, rather than to a failure of the quadratic scaling law itself. Attempts to fit more complex functions (e.g., adding a linear term) did not yield a statistically significant improvement in ${\chi_\nu}^2$, confirming that the pure quadratic form represents the most concise description of the data.
    \item[$\diamond$] \underline{Figure 3(c).} Data were fit to a linear function of the form $\beta = \alpha \, {Q_0}^{-1}$ with the intercept fixed at zero using instrumental weighting based on experimental uncertainties. The fit yields $\alpha = 0.24 \pm 0.01$~K$^{-1}$, adj-$R^2 = 0.98$, and ${\chi_\nu}^2 = 1.49$, indicating a good description of the data.
    \item[$\diamond$] \underline{Figure 5.} Data were fit to a lognormal function of the form
    \begin{equation}
        \textrm{TLSs with }\gamma_i = \frac{A}{\sqrt{2\pi} \sigma E}\exp{-\frac{\left(\ln{E / E_c}\right)^2}{2\sigma^2}}
        \label{equationlognormal}
    \end{equation}
    using unweighted least squares due to the lack of uncertainties. The fit for the longitudinal component $\gamma_{i,\ell}$ produced $A = 159.92\pm2.46$, $E_c = 1.25\pm0.02$, $\sigma = 0.67\pm0.01$, and adj-$R^2 = 0.97$. The fit for the transverse component $\gamma_{i,t}$ produced $A = 168.29\pm2.64$, $E_c = 0.72\pm0.01$, $\sigma = 0.64\pm0.01$, and adj-$R^2 = 0.98$, both indicating a good description of the data.
    \item[$\diamond$] \underline{Figure 6 inset.} Data were fit to a power-law function of the form $\gamma = b\,\bar{P}^{-1/3}$ using instrumental weighting based on experimental uncertainties. The fit yields $b = (3.04 \pm 0.14)\times10^{-5}$ J$^{2/3}$\,m$^{-1}$, adj-$R^2 = 0.90$, and ${\chi_\nu}^2 = 0.63$, indicating a good description of the data.
\end{itemize}

\vspace{1.0 cm}

\subsection{Preparation conditions and properties of the \textit{a}-Si films}

Table~\ref{table1} shows the data obtained from the structural characterization and the sound velocity and mechanical loss measurements, while Table~\ref{table2} summarizes the data obtained from the specific heat measurements.

As discussed in the manuscript, we tried to fit the $a$-Si data using the soft-potential model (SPM) with the function $C_\textrm{P} = c_\textrm{TLS}T + c_\textrm{D}T^3 + c_\textrm{sm}T^5$, where $c_\textrm{TLS}$ is the TLS specific-heat coefficient, $c_\textrm{D}$ the Debye specific-heat coefficient, and $c_\textrm{sm}$ the soft modes specific-heat coefficient~\cite{Ramos2004}. The SPM does not provide a satisfactory description of the $a$-Si data, because the coefficients $c_\textrm{TLS}$ and $c_\textrm{sm}$ are proportional to each other, but the $a$-Si data requires $c_\textrm{sm} \sim 0$, while the linear term varies by two orders of magnitude, from vanishingly small to significantly large. We also tried to fit the $a$-Si using the unconstrained function $C_\textrm{P} = c_1T + c_3T^3 + c_5T^5$, where each coefficient is independent from each other, but in all cases we obtained $c_5 \simeq 0$ within error bars (see Table~\ref{table2}), in agreement with previous results for $a$-Si reported in Ref.~\cite{Queen2013}. Therefore, we used the canonical function $C_\textrm{P} = c_1T + c_3T^3$, as described in the manuscript.

The specific heat parameters $c_1$, $c_\textrm{D}$, $c_\textrm{ex}$ and $c_5$, shown in Table~\ref{table2}, were obtained by fitting the expression $C_\textrm{P} = c_1 T + c_3T^3 + c_5T^5$, where $c_3 = c_\textrm{D} + c_\textrm{ex}$, with $c_\textrm{D}$ the Debye specific-heat coefficient calculated from the measured atomic density $n_\textrm{at}$ and longitudinal and transverse sound velocities $v_\ell$ and $v_\textrm{t}$ as $c_\textrm{D} = (12\pi^4/5) N_\textrm{A}k_\textrm{B} {(T/T_\textrm{D})}^3$, where $T_\textrm{D} = (\hbar/k_\textrm{B}) (6\pi^2n_\textrm{at} [1/(3{v_\ell}^3) + 2/(3{v_\textrm{t}}^3)]^{-1})^{1/3}$ is the Debye temperature~\cite{Molina-Ruiz2021a}. The fits were performed over the temperature range from 2 to 10~K and yielded adjusted R$^2$ values greater than 0.975.

\begin{table*}[!h]
    \newcolumntype{R}{>{\color{Crimson}}c}
    \setlength{\tabcolsep}{10 pt}
    \centering
    \caption{Summary of structural, elastic and acoustic data: sample number, growth temperature $\textrm{T}_\textrm{S}$, growth rate r, thickness $t$, atomic density $n_{\text{at}}$, shear modulus $G$, longitudinal sound velocity $v_{\ell}$, transverse sound velocity $v_\textrm{t}$, and temperature-independent mechanical loss ${Q_0}^{-1}$.\\}
    \setcellgapes{2.5pt}
    \makegapedcells
    \begin{tabular}{c c c c c c c c c} \hline \hline
	Sample & $\textrm{T}_\textrm{S}$ & r & $t$ & $n_{\text{at}}$ & $G$ & $v_{\ell}$ & $v_\textrm{t}$ & ${Q_0}^{-1}$ \\
 	 &  &  &  & x\,10$^{22}$ &  & x\,10$^{3}$ & x\,10$^{3}$ & x\,10$^{-6}$ \\
    	 & (\degree C) & (\si{\angstrom\per\second}) & (nm) & (\si{at.cm^{-3}}) & (GPa) & (\si{\meter\per\second}) & (\si{\meter\per\second})  & \\ \hline
    1 & 50 & 0.5 & 19$\pm$1 & 4.0$\pm$0.1 & - & - & - & - \\
    2 & 50 & 0.5 & 24$\pm$1 & 4.1$\pm$0.1 & - & - & - & - \\
    3 & 50 & 0.5 & 34$\pm$1 & 4.2$\pm$0.1 & - & 7.8$\pm$0.9$^\textrm{c}$ & - & - \\
    
    4$^\textrm{a}$ & 50 & 0.5 - 1 & 112 & 4.3 & - & 8.0 & - & - \\
    5$^\textrm{a}$ & 50 & 0.5 - 1 & 278 & 4.4 & 35 & 7.4 & 4.1 & - \\
    6$^\textrm{a}$ & 200 & 0.5 - 1 & 153 & 4.5 & - & 8.5 & - & - \\
    7$^\textrm{a}$ & 200 & 0.5 - 1 & 319 & 4.6 & 46 & 8.8 & 4.8 & - \\
    8$^\textrm{a}$ & 400 & 0.5 - 1 & 310 & 4.9 & 58 & 8.7 & 5.1 & - \\

    9 & 50 & 0.05 & 21$\pm$1 & 4.0$\pm$0.1 & 31.6$\pm$1.8 & - & 4.1$\pm$0.1 & 280$\pm$14 \\
	10 & 50 & 0.5 & 23$\pm$1 & 4.1$\pm$0.1 & 29.8$\pm$1.5 & - & 4.0$\pm$0.1 & 330$\pm$17 \\
    11 & 50 & 2.5 & 30$\pm$1 & 4.2$\pm$0.1 & 33.4$\pm$1.2 & - & 4.1$\pm$0.1 & 230$\pm$12 \\

    12 & 50 & 0.05 & 109$\pm$1 & 4.5$\pm$0.1 & 36.3$\pm$0.3 & - & 4.2$\pm$0.1 & 170$\pm$9 \\
    13 & 50 & 0.5 & 108$\pm$1 & 4.4$\pm$0.1 & 36.9$\pm$0.3 & 7.8$\pm$0.5$^\textrm{c}$ & 4.2$\pm$0.1 & 180$\pm$9 \\
    14 & 50 & 2.5 & 105$\pm$1 & 4.2$\pm$0.1 & 35.7$\pm$0.3 & - & 4.3$\pm$0.1 & 170$\pm$9 \\

    15 & 50 & 0.5 & 317$\pm$1 & 4.5$\pm$0.1 & 36.8$\pm$0.2 & 7.6$\pm$0.2 & 4.2$\pm$0.1 & 140$\pm$7 \\

    16$^\textrm{b}$ & 225 & 0.5 & 61$\pm$1 & 4.6$\pm$0.1 & 41.1$\pm$0.6 & - & 4.4$\pm$0.1 & 70$\pm$4 \\
    17$^\textrm{b}$ & 225 & 0.5 & 310$\pm$1 & 4.7$\pm$0.1 & 48.7$\pm$0.2 & - & 4.7$\pm$0.1 & 42$\pm$2 \\
    
    18$^\textrm{b}$ & 425 & 0.5 & 59$\pm$1 & 4.9$\pm$0.1 & 58.4$\pm$0.6 & 8.3$\pm$0.5$^\textrm{c}$ & 5.1$\pm$0.1 & 20$\pm$1 \\
    19$^\textrm{b}$ & 425 & 0.5 & 299$\pm$1 & 4.9$\pm$0.1 & 61.3$\pm$0.2 & - & 5.2$\pm$0.1 & 4.2$\pm$0.2 \\ \hline \hline

    \end{tabular}
    \begin{tablenotes}
    \footnotesize
      \item $^\textrm{a}$ Data partially reported in Ref.~\cite{Queen2013}.
      \item $^\textrm{b}$ Data partially reported in Ref.~\cite{Molina-Ruiz2021}.
      \item $^\textrm{c}$ The thickness of these samples is 33 nm (for sample 3), 91 nm (for sample 13), and 96 nm (for sample 18).\\~\\
    \end{tablenotes}
    \label{table1}
\end{table*}

\begin{table*}[!h]
    \newcolumntype{R}{>{\color{Crimson}}c}
    \setlength{\tabcolsep}{10 pt}
    \centering
    \caption{Summary of thermal data: sample number, linear specific-heat coefficient $c_1$, Debye specific-heat coefficient $c_\textrm{D}$, cubic excess specific-heat coefficient $c_{ex}$, fifth specific-heat coefficient $c_5$, transverse component of the coupling constant $\gamma_\textrm{t}$, determined using Eq. 6 as described in the manuscript, and coupling constant $\gamma$, obtained from averaging the phonon polarizations in an isotropic medium as $\gamma^2 = \frac{1}{3}{\gamma_\ell}^2 + \frac{2}{3}{\gamma_\textrm{t}}^2$, where ${\gamma_\ell}^2 = 2.5 {\gamma_\textrm{t}}^2$ has been experimentally obtained for several amorphous solids~\cite{Berret1988}.\\}
    \setcellgapes{2.5pt}
    \makegapedcells
    \begin{tabular}{c c c c c c c} \hline \hline
	Sample & $c_1$ & $c_\textrm{D}$ & $c_\textrm{ex}$ & $c_5$ & $\gamma_\textrm{t}$ & $\gamma$ \\
 	 & x\,10$^{-4}$ & x\,10$^{-5}$ & x\,10$^{-5}$ & x\,10$^{-7}$ &  & \\
    	 & (\si{\joule\per\mole\per\square\kelvin}) & (\si{\joule\per\mole\per\kelvin\tothe{4}}) & (\si{\joule\per\mole\per\kelvin\tothe{4}}) & (\si{\joule\per\mole\per\kelvin\tothe{6}}) & (meV) & (meV) \\ \hline
    1 & 72$\pm$6 & 2.4$\pm$0.4 & 10.9$\pm$0.5 & 0.6$\pm$1.3 & 31$\pm$4 & 38$\pm$5 \\
    2 & 157$\pm$19 & 2.6$\pm$0.4 & 7.3$\pm$0.4 & 0.0$\pm$1.4 & 21$\pm$3 & 26$\pm$3 \\
    3 & 57$\pm$2 & 2.0$\pm$0.3 & 10.4$\pm$0.3 & 0.0$\pm$3.4 & 32$\pm$5 & 39$\pm$6 \\
    
    4$^\textrm{a}$ & 16$\pm$2 & 1.8$\pm$0.3 & 4.1$\pm$0.3 & 0.0$\pm$2.3 & 56$\pm$13 & 69$\pm$16 \\
    5$^\textrm{a}$ & 1.9$\pm$0.2 & 1.8$\pm$0.3 & 2.1$\pm$0.3 & 0.2$\pm$0.3 & 173$\pm$54 & 211$\pm$66 \\
    6$^\textrm{a}$ & 8.0$\pm$0.8 & 1.2$\pm$0.2 & 4.2$\pm$0.2 & 0.0$\pm$4.6 & 51$\pm$7 & 62$\pm$9 \\
    7$^\textrm{a}$ & 1.8$\pm$0.2 & 1.1$\pm$0.2 & 1.1$\pm$0.2 & 0.0$\pm$0.8 & 110$\pm$22 & 135$\pm$27 \\
    8$^\textrm{a}$ & 0.10$\pm$0.01 & 0.9$\pm$0.1 & 0.4$\pm$0.1 & 0.1$\pm$0.3 & 149$\pm$295 & 182$\pm$362 \\ \hline \hline
    \end{tabular}
    \begin{tablenotes}
    \footnotesize
      \item $^\textrm{a}$ Data partially reported in Ref.~\cite{Queen2013}.\\~\\
    \end{tablenotes}
    \label{table2}
\end{table*}

\newpage

\bibliography{references}